\documentclass[a4paper,onecolumn,11pt]{quantumarticle}
\pdfoutput=1
\usepackage[utf8]{inputenc}
\usepackage[english]{babel}
\usepackage[T1]{fontenc}
\usepackage{amsmath}
\usepackage{hyperref}
\usepackage{xurl}   
\usepackage{tikz}
\usepackage{graphicx}
\usepackage{quantikz}
\usepackage{comment}
\usepackage{float}
\usepackage{bbm}
\usepackage{bm}
\usepackage{caption}
\usepackage{subcaption}
\usepackage{braket}
\usepackage{physics}
\usepackage{dsfont}
\usepackage{amsfonts}
\usepackage{lscape}
\usepackage{xcolor}
\usepackage[normalem]{ulem}

\newcommand{\kket}[1]{\left\Vert #1\right\rangle}

\newcommand{\I}{\mathrm{i}}

\begin{document}

\title{Dissipative Quantum Fourier Transform}
\author{Nadir Samos Sáenz de Buruaga}
\affiliation{CeFEMA-LaPMET, Physics Department, Instituto Superior Técnico, Universidade de Lisboa, 1049-001 Lisboa, Portugal}
\affiliation{Departamento de Física, Universidad de Burgos, Pza. Misael Bañuelos s.n., 09001 Burgos, Spain}
\orcid{0000-0003-4360-5854}
\email{nadir.samos@gmail.com}

\author{Kristian Wold}
\affiliation{Department of Computer Science, OsloMet – Oslo Metropolitan University, N-0130 Oslo, Norway}
\author{Julien Br\'ehier}
\affiliation{Institute for theory of statistical physics, RWTH Aachen University, Otto-Blumenthal-Str. 52074 Aachen}

\author{Sergey Denisov}
\affiliation{Department of Computer Science, OsloMet – Oslo Metropolitan University, N-0130 Oslo, Norway}
\affiliation{NordSTAR – Nordic Center for Sustainable and Trustworthy AI Research, N-0166 Oslo, Norway}

\author{David J. Luitz}
\affiliation{Institute of Physics, University of Bonn, Nu\ss allee 12, 53115 Bonn}

\author{Karol {\.Z}yczkowski}
\affiliation{Faculty of Physics, Astronomy and Applied Computer Science, Jagiellonian University, ul. \L{}ojasiewicza 11, 30-348 Krak{\'o}w, Poland.}

\author{Toma\v{z} Prosen}
\affiliation{Faculty of Mathematics and Physics, University of Ljubljana, Jadranska 19, SI-1000 Ljubljana, Slovenia}
\affiliation{Institute of Mathematics, Physics and Mechanics, Jadranska 19, SI-1000 Ljubljana, Slovenia}

\author{Pedro Ribeiro}
\affiliation{CeFEMA-LaPMET, Physics Department, Instituto Superior Técnico, Universidade de Lisboa, 1049-001 Lisboa, Portugal}
\affiliation{Beijing Computational Science Research Center, Beijing 100193, China}
\maketitle

\begin{abstract}

The Quantum Fourier Transform (QFT) lies at the core of many quantum algorithms. When its gates are executed one after another under a static perturbation acting on the whole register, errors add up coherently and the infidelity grows as the cube of the number of qubits $n$. Prosen and \v{Z}nidari\v{c} showed that an equivalent circuit with twice as many gates (here, iQFT) restores the quadratic growth set by the circuit length. We ask when the extra gates pay off in the presence of dissipation. For a static random-matrix perturbation of strength $\delta$ acting after each gate, as in their model, combined with random Kraus maps of weight $\kappa$, we show that on average the dissipation acts as a global depolarising channel, whatever its Kraus rank, and we evaluate the coherent contribution exactly to second order. The iQFT is preferable below a dissipation strength $\kappa_\star\propto n\,\delta^2$ that grows linearly with $n$; at fixed target fidelity the acceptable window of noise parameters closes as $n^{-4}$ and becomes dominated by the iQFT. 
\end{abstract}

\section{Introduction}
\label{sec:introduction}

The Quantum Fourier Transform (QFT)~\cite{Shor94,Coppersmith94} is one of the central primitives of quantum computation. It appears in Shor's factoring algorithm~\cite{Shor97}, quantum phase estimation~\cite{Kitaev95}, algorithms for hidden subgroup problems~\cite{Lomont04,Nielsen_Chuang}, quantum simulation and quantum arithmetic~\cite{QFT_Comp_Basis,Qarithmetic_Draper,Qarithmetic_Ruiz,Qarithmetic_cSahin}. Its importance is therefore not only algorithmic but architectural: understanding how the QFT fails under realistic noise is a useful probe of how structured quantum circuits behave on imperfect hardware.

A distinctive feature of the standard QFT circuit is its highly regular gate schedule. This regularity is useful for implementation, but it also makes the circuit sensitive to temporally correlated coherent errors. In Ref.~\cite{ProsenZnidaric2001}, Prosen and \v{Z}nidari\v{c} showed that a fixed residual unitary perturbation can accumulate coherently along the QFT circuit, producing an $O(n^3)$ scaling of the integrated noise-correlation sum with the number of qubits $n$. They proposed a less regular implementation, which we call the improved QFT (iQFT)\footnote{We keep the acronym of Ref.~\cite{ProsenZnidaric2001}. It should not be confused with the inverse QFT, for which the same acronym is often used.}, in which each controlled-phase gate is replaced by a non-diagonal two-qubit gate, and the replacement is undone by an equal number of additional two-qubit gates at the end of each block, so as to scramble the Heisenberg evolution of the perturbation. This reduces the correlation sum to $O(n^2)$, the natural lower bound set by the circuit length, and thereby improves robustness against static coherent noise. Related work further connected such improvements to the ergodicity of the gate sequence~\cite{ProsenErgodicity2002}, studied the stability of the QFT against static gate defects~\cite{NamBlumel14}, and weighed the gain of the iQFT against the cost of its extra gates for a model Ising quantum computer with unitary errors~\cite{Celardo05}; fidelity decay under static imperfections is reviewed in Refs.~\cite{Frahm04,Gorin06}.

However, this advantage comes with a cost. The iQFT contains more gates than the standard QFT. A longer circuit has a larger space-time volume and is therefore more exposed to incoherent errors such as relaxation, dephasing, leakage, or more general dissipative coupling to environmental degrees of freedom. Thus, the circuit that is preferable for coherent time-correlated noise need not be preferable once dissipative noise is also present. The central question of this work is precisely this competition: when does the correlation-suppression benefit of the iQFT outweigh the additional dissipative cost of its longer implementation?

This question is especially relevant for near-term processors, where coherent and incoherent noise mechanisms coexist. Coherent errors may arise from residual couplings, calibration errors, or crosstalk, while dissipative errors are commonly modelled using Lindblad dynamics or completely positive trace-preserving Kraus maps~\cite{Lindblad1976,GKS1976,Breuer_Petruccione,Wilde_2013}. Time-correlated noise models and their experimental characterisation have also become increasingly important in assessing algorithmic performance~\cite{Schultz2021}. Although error mitigation can reduce bias in measured observables at the cost of sampling overhead~\cite{Temme2017,Li2017,Endo2018,Cai2023}, the present work focuses instead on a complementary, circuit-level question: how much can one gain by rewriting the circuit, at fixed noise? 

We model the combined coherent-dissipative setting using diluted-unitary quantum channels~\cite{Sa2020PRB,Pereira25}. The coherent component is controlled by a perturbation strength $\delta$, while the dissipative component is controlled by a mixing parameter $\kappa$. Within this framework, we derive an analytical expression for the noise-averaged state fidelity and compare the standard QFT and iQFT schedules. We find that purely dissipative noise favours the shorter standard QFT, whereas time-correlated coherent noise favours the iQFT. In the mixed regime, the crossover is controlled by a critical dissipation strength
\[
    \kappa_\star \simeq 2A\, n\delta^2 ,\qquad A\simeq 0.49,
\]
below which the iQFT gives the higher fidelity. Thus, for fixed coherent noise strength, the dissipative tolerance of the iQFT advantage grows linearly with system size, even though the absolute fidelity may still become small for large circuits. This holds within the noise model of Ref.~\cite{ProsenZnidaric2001}, in which gates are executed sequentially and a static $n$-body perturbation acts on the whole register after each of them.

Our analysis assumes an all-to-all qubit connectivity, as is approximately available in trapped-ion and Rydberg-atom architectures~\cite{TrappedQC,webber2020efficientqubitroutingglobally,strohm2024ionbasedquantumcomputinghardware,Grzesiak_2020,Chen_2024,Wintersperger_2023,Saffman_2016,Evered_2023}. This is a favourable setting for the iQFT, since in lower-connectivity architectures its additional two-qubit gates may require extra SWAPs.

The paper is organised as follows. In Sec.~\ref{sec:preliminaries} we review the standard and improved QFT schedules and define the coherent and dissipative noise models. In Sec.~\ref{sec:results} we compare the schedules under separate and combined noise protocols, and derive the threshold separating their regimes of advantage. In Sec.~\ref{sec:conclusions} we summarise the implications for QFT implementation on noisy devices.

\section{Background and definitions}
\label{sec:preliminaries}
\subsection{Improved Quantum Fourier Transform}

In the following, we consider a register of $n$ qubits, labelled $0,\ldots,n-1$, with Hilbert-space dimension $N=2^n$. 

The improved Quantum Fourier Transform was introduced by Prosen and \v{Z}nidari\v{c}~\cite{ProsenZnidaric2001} as a rewriting of each QFT block, with additional gates, designed to break the temporal correlation structure of static coherent noise. 

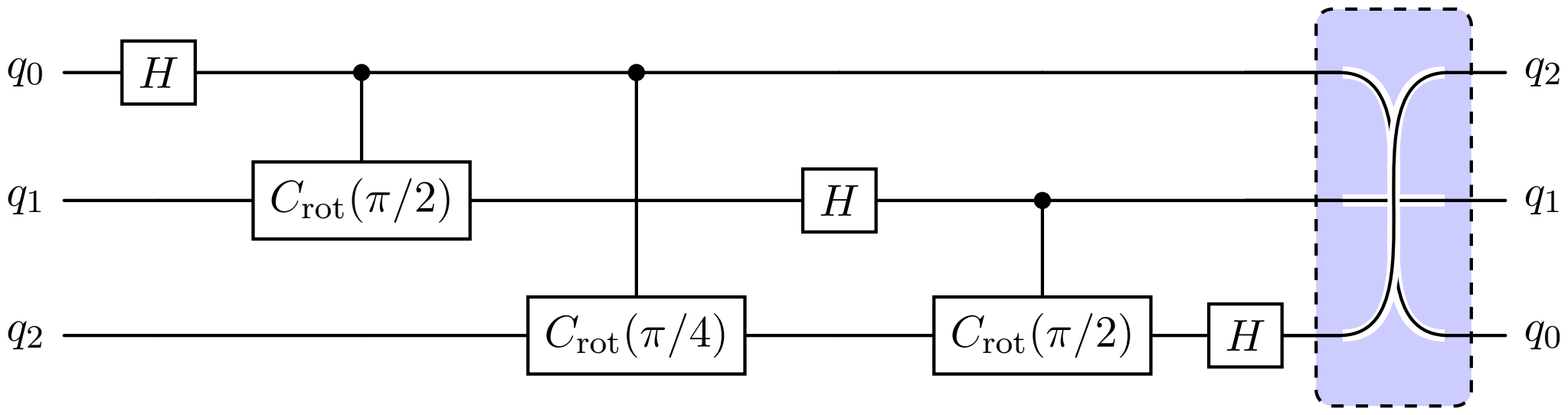
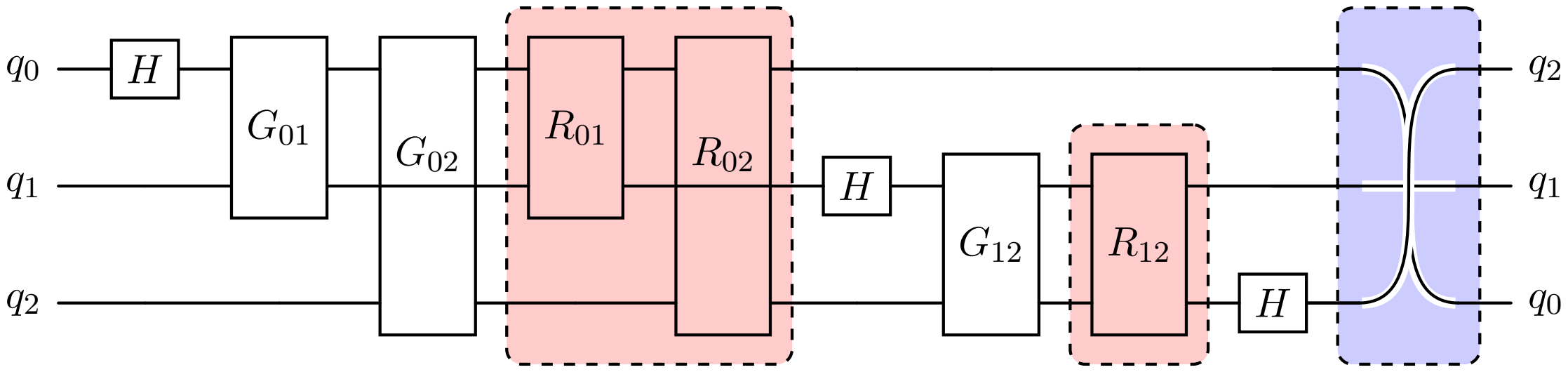
\begin{figure}
\centering
\begin{subfigure}[b]{\textwidth}
\centering
\begin{quantikz}
\lstick{$q_0$} & \gate{H} & \ctrl{1} & \ctrl{2} & & & & \permute{3,2,1}\gategroup[3,steps=1,style={dashed,rounded corners,fill=blue!20, inner xsep=2pt},background]{} & \rstick{$q_2$}\\
\lstick{$q_1$} & & \gate{C_\mathrm{rot}(\pi/2)} & & \gate{H} & \ctrl{1} & & &\rstick{$q_1$}\\
\lstick{$q_2$} & & & \gate{C_\mathrm{rot}(\pi/4)} & & \gate{C_\mathrm{rot}(\pi/2)} & \gate{H} & & \rstick{$q_0$}
\end{quantikz}
\caption{QFT.}
\label{fig:sub_circ_qft}
\end{subfigure}
\vfill
\begin{subfigure}[b]{\textwidth}
\centering
\begin{quantikz}[transparent]
\lstick{$q_0$} & \gate{H} & \gate[2]{G_{01}} & \gate[3,label style={yshift=0.3cm}]{G_{02}} & \gate[2]{R_{01}}\gategroup[3,steps=2,style={dashed,rounded corners,fill=red!20, inner xsep=2pt},background]{} & \gate[3,label style={yshift=0.3cm}]{R_{02}} & & & & & \permute{3,2,1}\gategroup[3,steps=1,style={dashed,rounded corners,fill=blue!20, inner xsep=2pt},background]{} & \rstick{$q_2$}\\
\lstick{$q_1$} & & & \linethrough & &\linethrough & \gate{H} & \gate[2]{G_{12}} & \gate[2]{R_{12}}\gategroup[2,steps=1,style={dashed,rounded corners,fill=red!20, inner xsep=2pt},background]{} & & & \rstick{$q_1$} \\
\lstick{$q_2$} & & & & & & & & & \gate{H} & & \rstick{$q_0$}
\end{quantikz}
\caption{iQFT.}
\label{fig:sub_circ_iqft}
\end{subfigure}
\caption{Circuits for $n=3$ showing the differences between the two schedules, (a) QFT and (b) iQFT; the additional gates (in the red boxes) in the iQFT are the $R_{ij}$ of Eq.~\eqref{eq:iqft_block}. The blue box shows the reordering of the computational basis that is usually performed at the end of the QFT. It is not accounted for in this study, since it can be implemented noiselessly by relabelling the outcomes in post-processing.}
\label{fig:circuits}
\end{figure}

Both schedules proceed qubit by qubit through the register: a Hadamard $H$ gate is applied to qubit $i$, followed by controlled-phase gates $C_\mathrm{rot}(i,j)$ for each subsequent qubit $j>i$, each imparting a phase $\exp(\I\pi/2^{j-i})$ on the $\ket{11}_{ij}$ component.
In the standard QFT schedule, the $i$-th block is
\begin{equation}
    B_i^\mathrm{QFT}
    =
    \left(
    \overleftarrow{\prod_{j=i+1}^{n-1}}
    C_\mathrm{rot}(i,j)
    \right) H_i ,
    \label{eq:qft_block}
\end{equation}
where the ordered product denotes the right-to-left composition: \[  \overleftarrow{\prod_{a=1}^{m}} X_a \equiv X_m X_{m-1}\cdots X_1\ .\]
The full QFT schedule, up to the final bit-reversal permutation, is therefore:
\begin{equation}
    \mathcal{U}_\mathrm{QFT}
    =
    \overleftarrow{\prod_{i=0}^{n-1}}
    B_i^\mathrm{QFT}.
    \label{eq:sched}
\end{equation}
This gives the QFT its characteristic descending-staircase shape when viewed as a quantum circuit as shown in Fig.~\ref{fig:sub_circ_qft}.
Counting each Hadamard and each controlled-phase gate as one gate step, this schedule has depth
$T_\mathrm{QFT}= n(n+1)/2 \simeq n^2/2$, which coincides with the number of gates. Notice that the final bit-reversal permutation is not included in the count. 

The improved schedule inserts an additional two-qubit scrambling unitary $R_{ij}$, and defines
\begin{equation}
    G_{ij}=R_{ij}^\dagger C_\mathrm{rot}(i,j).
    \label{eq:g_gate}
\end{equation}

Following Ref.~\cite{ProsenZnidaric2001}, one convenient choice is for $R_{ij}$ to be a real, unitary, and traceless matrix; it can be decomposed as a two-qubit Clifford unitary
\[
    R_{ij}=X_i\,C_X(i,j)\,Z_jZ_i\,X_i ,
\]
where $X_i$ and $Z_i$ are the standard Pauli gates and $C_X(i,j)$ is a controlled-$X$ gate with control $i$ and target $j$. Equivalently, $R_{ij}=\ketbra{0}{0}_i\otimes \I Y_j+\ketbra{1}{1}_i\otimes Z_j$, which coincides with the matrix of Ref.~\cite{ProsenZnidaric2001} up to a factor $-Z_i$.
Both $R_{ij}$ and $G_{ij}$ are block-diagonal in qubit $i$, so that gates with the same $i$ and different $j$ commute. All the $R_{ij}$ can therefore be moved to the end of the block. This preserves the implemented QFT, up to the final bit reversal, while all its two-qubit gates become non-diagonal. The resulting double staircase, shown in Fig.~\ref{fig:circuits}, is the source of the additional scrambling used to reduce the coherent time-correlation build-up. Note that every $G_{ij}$ and $R_{ij}$ is locally equivalent to a controlled-NOT, whereas $C_\mathrm{rot}(i,j)$ is only weakly entangling for large $j-i$. On hardware where the error of a two-qubit gate grows with its entangling angle, the iQFT is thus penalised beyond the factor two in the number of gates considered here.

The corresponding iQFT block is
\begin{equation}
    B_i^\mathrm{iQFT}
    =
    \left(
    \overleftarrow{\prod_{j=i+1}^{n-1}} R_{ij}
    \right)
    \left(
    \overleftarrow{\prod_{j=i+1}^{n-1}} G_{ij}
    \right) H_i ,
    \label{eq:iqft_block}
\end{equation}
and the full iQFT schedule is
\begin{equation}
    \mathcal{U}_\mathrm{iQFT}
    =
    \overleftarrow{\prod_{i=0}^{n-1}}
    B_i^\mathrm{iQFT}.
    \label{eq:improved_sched}
\end{equation}
The extra $R_{ij}$ gates produce the double staircase structure shown in Fig.~\ref{fig:sub_circ_iqft}.
Since each controlled-phase gate is replaced by a $G_{ij}$ gate and followed by an additional $R_{ij}$ gate, the iQFT contains
$ T_\mathrm{iQFT} = n^2$ gate steps according to the same counting convention as before.

We consider an static residual Hamiltonian that acts on the whole register throughout the computation, as opposed to an error tied to a particular gate. Each ideal gate $U_t$ is perturbed as 
\begin{equation}
\tilde{U}_t = e^{-\I\delta V}U_t,
\end{equation}
where $V$ is a time-independent Hermitian matrix drawn from the Gaussian Unitary Ensemble (GUE) normalised so that $N^{-1}\overline{\Tr(V^2)}=1$ (see App.~\ref{sec:ann_sample}), and $\delta\in\mathbb{R}$ is the perturbation strength. The noisy circuit is
\begin{equation}
    \tilde{\mathcal{U}} = \overleftarrow{\prod_{t=1}^T}\tilde{U}_t.
    \label{eq:uni_noise}
\end{equation}

\subsection{Fidelity as a figure of merit}
\label{sec:sub_Fid}
To quantify the closeness between the ideal and the noisy implementations of the QFT, we consider the quantum fidelity,
which in the most general case of two density matrices $\rho$ and $\sigma$ takes the form 
\[
    \mathcal{F}(\rho,\sigma)
    =
    \Tr\!\left[
    \sqrt{\sqrt{\rho}\,\sigma\sqrt{\rho}}
    \right]^2 .
\]
However, since the reference state is always pure $\rho=\ket{\psi}\bra{\psi}$, the fidelity reduces to
\begin{equation}
    \mathcal{F}
    =
    \bra{\psi}\sigma\ket{\psi}\ .
    \label{eq:qsf}
\end{equation}
Throughout, $\mathcal F$ is averaged over Haar-random input states, and an overline denotes the average over the noise. Expanding to second order in the perturbation strength $\delta$ (see App.~\ref{app:fid_corr}) gives
\begin{equation}
\mathcal{F}_\delta = 1 - \delta^2\sum_{t,t'}C_{\mathrm{conn}}(t,t') + O(\delta^3),
\label{eq:fid_corr}
\end{equation}
where, for future convenience, we add the subscript $\delta$ to emphasise that it depends only on the unitary noise, and we introduce the connected two-time correlation function:
\begin{equation}
C_{\mathrm{conn}}(t,t')\equiv\frac{N}{N+1}\left[\frac{1}{N}\Tr\left(V_{t'}V_t\right) -\frac{1}{N^2}\Tr V_{t'}\,\Tr V_{t}\right],
\label{eq:conn}
\end{equation}
with $V_t$ the Heisenberg-evolved perturbation 
 \[V_t\equiv V(t,0)= \left(\overleftarrow{\prod_{i=1}^t} U_i\right)^\dagger V(t) \left( \overleftarrow{\prod_{i=1}^t} U_i \right )\ .\]
For the above schedule, $T_\mathrm{QFT}=n(n+1)/2$, implying a quadratic decay of fidelity in $n$.
If, on the contrary, the noise is static, $V(t)\equiv V$, then the fidelity depends on the nature of the unitaries. Averaging over the GUE (see App.~\ref{app:chi}) gives
\begin{equation}
    \overline{\mathcal{F}_\delta}=1-\delta^2\chi(n)+O(\delta^4),\qquad
    \chi(n)=\frac{N}{N+1}\sum_{t,t'=1}^{T}\left[\frac{\abs{\Tr U(t,t')}^2}{N^2}-\frac{1}{N^2}\right],
    \label{eq:chi_exact}
\end{equation}
where $U(t,t')$ is the ideal propagator between steps $t'$ and $t$. 

Ref.~\cite{ProsenZnidaric2001} shows that, for the standard schedule in Eq.~\eqref{eq:sched}, there is an accumulation of slowly decaying off-diagonal correlations due to the presence of long blocks of diagonal controlled-phase gates that produce a cubic scaling,
\begin{equation}
  \chi_\mathrm{QFT}(n)= A\,n^{3}+B\,n^2+O(n),\qquad A\simeq0.491,\qquad B\simeq-1.26
  \qquad\text{(QFT)}.
  \label{eq:corr}
\end{equation}
By contrast, the iQFT schedule recovers the quadratic decay by suppressing the off-diagonal correlations with the additional non-diagonal two-qubit gates, which scramble the perturbation within each block, yielding:
\begin{equation}
  \chi_\mathrm{iQFT}(n)= C\,n^{2}+O(n),\qquad C\simeq1.09
  \qquad\text{(iQFT)}.
  \label{eq:corr_imp}
\end{equation}

Although Eq.~\eqref{eq:chi_exact} can be evaluated exactly, it involves $O(T^2)\sim O(n^4)$ traces of $2^n\times2^n$ matrices, and it becomes impractical for larger $n$. The coefficients $A$, $B$ and $C$ are therefore obtained from a cubic (QFT) and a quadratic (iQFT) fit to the exact values of $\chi$ for $7\leq n\leq12$, listed in Table~\ref{tab:chi}. Changing the fitting window or adding corrections of order $1/n$ changes $A$ by at most $2\times10^{-3}$ and $C$ by a few per cent.

Since $\abs{\Tr U}^2\geq0$ and the diagonal terms contribute $T(1-1/N)$, $\chi$ satisfies $\chi\geq\frac{N}{N+1}(T-T^2/N^2)\simeq T$: the number of gates sets a lower bound, reached only if all off-diagonal correlations vanish. With $T_\mathrm{iQFT}=n^2$, $\chi_\mathrm{iQFT}/T_\mathrm{iQFT}\to C\simeq1.1$, so the iQFT is asymptotically within about $10\%$ of the lower bound set by its own length, whereas for the QFT this ratio grows as $2An$.

The difference between correlation sums of order $O(n^3)$ and $O(n^2)$ is the basic mechanism behind the improved coherent-noise stability of the iQFT.

As the perturbative decay of $\mathcal{F}_\delta$ is governed by the time autocorrelation function $C_{\mathrm{conn}}(t,t')$, these results have important consequences. For a static residual interaction, fidelity is preserved more effectively when the gate schedule causes these correlations to decay rapidly. As shown in Ref.~\cite{ProsenErgodicity2002}, increasing the ergodicity of the gate sequence generically accelerates this decay, thereby improving stability against coherent perturbations. It is therefore reasonable to expect that the average fidelity can be approximated in the weak noise regime by
\begin{equation}
    \overline{\mathcal{F}_{\delta}}
    \simeq
    e^{-\delta^2\chi(n)},
\label{eq:fid_delta_polynomials}
\end{equation}
with the exact $\chi(n)$ of Eq.~\eqref{eq:chi_exact} (Table~\ref{tab:chi}) or, for large $n$, Eqs.~\eqref{eq:corr} and~\eqref{eq:corr_imp}.
\begin{table}[h!]
\centering

\caption{Exact coherent exponent $\chi(n)$, Eq.~\eqref{eq:chi_exact}, for the QFT and the iQFT. The first two lines give the number of gate steps. The coefficients of Eqs.~\eqref{eq:corr} and~\eqref{eq:corr_imp} are fitted to the values for $7\leq n\leq12$.}
\label{tab:chi}
\small
\begin{tabular}{lrrrrrrrrrr}
\hline
$n$ & 3 & 4 & 5 & 6 & 7 & 8 & 9 & 10 & 11 & 12\\
\hline
$T_\mathrm{QFT}$  & 6 & 10 & 15 & 21 & 28 & 36 & 45 & 55 & 66 & 78\\
$T_\mathrm{iQFT}$ & 9 & 16 & 25 & 36 & 49 & 64 & 81 & 100 & 121 & 144\\
\hline
$\chi$, QFT        & 10.20 & 24.42 & 48.24 & 84.39 & 135.7 & 205.1 & 295.6 & 410.0 & 551.3 & 722.5\\
$\chi$, iQFT       & 11.12 & 22.07 & 35.89 & 52.01 & 70.27 & 90.64 & 113.2 & 137.8 & 164.7 & 193.8\\
\hline
\end{tabular}
\end{table}

\subsection{Dissipative noise protocols}
\label{sec:sub_Noise}

In order to generalise this framework to the more realistic setting of noisy quantum circuits, we need to consider the presence of dissipation, which is not captured by the unitary noise model above. 
For this case, we must consider the evolution of density matrices instead of pure states, and the noise is described by quantum channels instead of unitary perturbations. The full noisy circuit as a density-matrix channel is thus given by the composition of the individual channels,
\begin{equation}
    \rho_{T}=\Bigl(\overleftarrow{\prod_{t=1}^T} \Phi_t\Bigr)(\rho_0)=\Phi_T(\Phi_{T-1}(\dots\Phi_1(\ket{\psi_0}\bra{\psi_0}))).
        \label{eq:full_noise}
\end{equation}

We model this combined coherent-dissipative setting using diluted-unitary quantum channels~\cite{Sa2020PRB,Pereira25,Wold2024SingleRing,Samos2026dissinoise}, which are convex combinations of a coherently perturbed unitary channel and a dissipative Kraus map. The channel for the $t$-th gate is
\begin{equation}
    \Phi_t(\rho)
    =
    (1-\kappa)\,
    \tilde U_t\rho\tilde U_t^\dagger
    +
    \kappa
    \sum_{\mu=1}^{r}
    K_{\mu,t}\rho K_{\mu,t}^\dagger ,
    \label{eq:diluted_channel}
\end{equation}
where
\begin{equation}
    \sum_{\mu=1}^{r}
    K_{\mu,t}^\dagger K_{\mu,t}
    =
    \mathds{1}_{N}.
    \label{eq:kraus_normalization}
\end{equation}
The parameter $\kappa\in[0,1]$ is the probability weight of the dissipative branch. The Kraus operators are generated as $N\times N$ sub-blocks of an $rN\times rN$ Haar-random unitary from the Circular Unitary Ensemble, as described in App.~\ref{sec:ann_sample}.

For the following computations, it is convenient to vectorise the density matrices $\rho \to \kket{\rho}$:
\begin{equation}
    \kket{A\rho B^\dagger}
    =
    \left(A\otimes B^*\right)\kket{\rho},
    \label{eq:super}
\end{equation}
and therefore the channel in Eq.~\eqref{eq:diluted_channel} is represented by the superoperator
\begin{equation}
    W_t
    =
    (1-\kappa)\,
    \tilde U_t\otimes \tilde U_t^*
    +
    \kappa
    \sum_{\mu=1}^{r}
    K_{\mu,t}\otimes K_{\mu,t}^* .
    \label{eq:vectorized_channel}
\end{equation}

Some notes on the generality of this noise model are in order. The coherent branch is a direct generalisation of the unitary noise model of Ref.~\cite{ProsenZnidaric2001}, and reduces to it when $\kappa=0$. The dissipative branch describes an environment that acts on the whole register without any spatial structure. Structured channels, such as local dephasing or amplitude damping, correspond to particular choices of the $K_{\mu,t}$ that are not typical members of the ensemble.

Drawing the Kraus maps independently at each step corresponds to a memoryless environment, reinitialised between gates, while a single Kraus map fixed for the whole circuit corresponds instead to a static environment. The rank $r$ controls the character of a single realisation. For $r=1$ the dissipative branch is a random unitary error, whereas for $r>1$ the map is genuinely dissipative and generically non-unital. The average fidelity, however, does not depend on $r$ (see App.~\ref{app:avg_fid}, Eq.~\eqref{eq:rank_ind}), and this holds for every $r\geq1$, including $r=1$. We therefore use low-rank Kraus maps to reduce the sampling cost in our simulations. Notice that, to leading order, the fidelity depends on $\delta^2$ and $\kappa$.

The noise model presented here assumes all-to-all qubit connectivity and sequential gates. In lower-connectivity architectures, such as one-dimensional nearest-neighbour layouts, the iQFT, which addresses each pair of qubits twice, requires additional SWAP gates, whereas for the standard QFT the routing SWAPs can be merged with the controlled phases without increasing the number of two-qubit gates~\cite{Fowler04,Maslov07}. We therefore focus on all-to-all settings, as approximately realised in trapped-ion~\cite{TrappedQC,webber2020efficientqubitroutingglobally,strohm2024ionbasedquantumcomputinghardware,Grzesiak_2020,Chen_2024} and Rydberg-atom~\cite{Wintersperger_2023,Saffman_2016,Evered_2023} architectures.

\section{Results}
\label{sec:results}

We now compare the standard QFT and the iQFT under the noise protocols introduced above, with the aim of understanding two competing effects. On the one hand, the iQFT suppresses the long-time correlations generated by a static coherent perturbation. On the other hand, it uses more gates and is therefore more exposed to dissipative or uncorrelated errors. We first isolate these mechanisms by considering coherent and dissipative noise separately, and then study the combined regime in which both $\delta$ and $\kappa$ are nonzero.

\subsection{Separate coherent and dissipative noise protocols}
\label{sec:sub_cubic}

\begin{figure}
    \centering
    \includegraphics[width=0.49\linewidth]{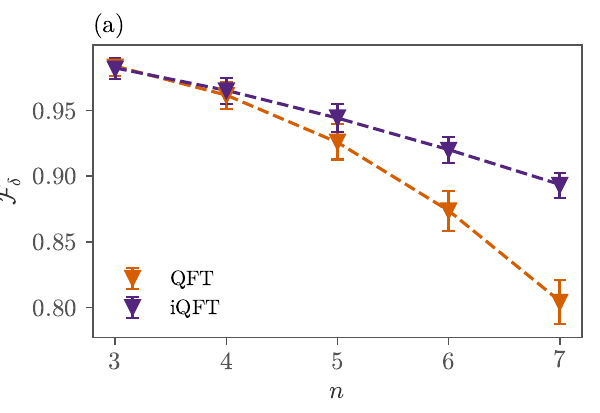}
    \includegraphics[width=0.49\linewidth]{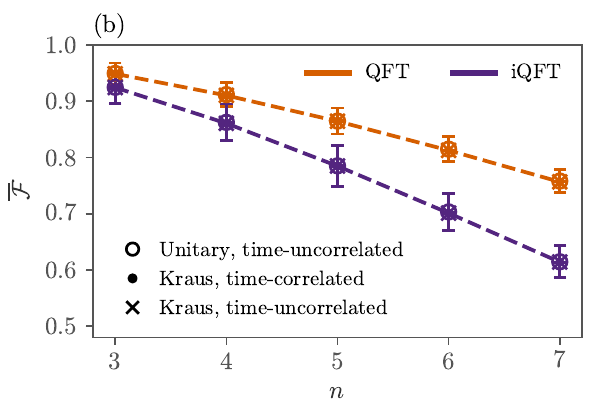}
    \caption{Average fidelity of the QFT (red) and iQFT (purple) as a function of the number of qubits $n$, for Haar-random inputs. (a) Static unitary noise, $\delta=0.04$. Symbols: simulation; dashed lines: $e^{-\delta^2\chi(n)}$ with the exact $\chi(n)$ of Eq.~\eqref{eq:chi_exact}. (b) Time-uncorrelated unitary noise with $\delta=0.1$ (circles) and random Kraus noise with $r=2$ and $\kappa=0.01$, redrawn at each step (crosses) or kept fixed (dots). Dashed lines: Eq.~\eqref{eq:avg_fid_exact} with $\overline{\mathcal F_\delta}=1$ and $\kappa=0.01$. Error bars are standard deviations over realisations of the noise and of the input state; those of the Kraus data are smaller than the symbols. In (a) the iQFT is favoured for $n\geq4$; in (b) it is penalised by its length.}
    \label{fig:time_correlation}
\end{figure}

Fig.~\ref{fig:time_correlation} shows the average fidelity of the two schedules as the number of qubits increases. For static coherent noise, the numerical data reproduce the mechanism of Ref.~\cite{ProsenZnidaric2001}: the standard QFT accumulates a cubic contribution in $n$, while the iQFT suppresses this term. Both follow $e^{-\delta^2\chi(n)}$ with $\chi(n)$ computed from Eq.~\eqref{eq:chi_exact}. Observe that this is the only protocol in Fig.~\ref{fig:time_correlation} for which the longer iQFT circuit gives a clear advantage.

The situation changes when the coherent perturbation is uncorrelated from one gate to the next. In that case the off-diagonal time correlations do not build up coherently, so there is no cubic contribution for the iQFT to remove. The additional $n(n-1)/2$ two-qubit gates of the iQFT then become a burden, and the shorter standard QFT gives the larger fidelity. The same conclusion holds for dissipative noise, both when the Kraus map is fixed throughout the circuit and when it is independently redrawn at each step. As can be seen in Fig.~\ref{fig:time_correlation}(b), both cases give the same average fidelity within our statistical error. Clearly, both cases coincide in the limit of very weak dissipation $\kappa T\ll1$ and differences can only come from two or more dissipative events, whose probability is of order $(\kappa T)^2$. Hence, the main effect of the dissipative noise is an overall decay of the fidelity, rather than a change in the correlation structure of the coherent perturbation.

\subsection{Combined coherent and dissipative noise}
\label{sec:sub_results}

We next consider the full noise model with both $\delta\neq0$ and $\kappa\neq0$. In this regime, the two schedules compete directly: the iQFT has a larger coherent-noise fidelity at $\kappa=0$, but it also has a steeper dissipative slope because it contains more noisy gate steps.

To characterise this trade-off, we again resort to the fidelity of Eq.~\eqref{eq:qsf}. In App.~\ref{app:avg_fid}, we include the detailed computation of the average of this quantity $\overline{\mathcal{F}}$ over the realisations of the dissipative noise. The final expression is
 \begin{equation}
    \overline{\mathcal{F}}=\frac{1}{N}+(1-\kappa)^T(\overline{\mathcal{F}_\delta}-\frac{1}{N}),
    \label{eq:avg_fid_exact}
\end{equation}
where $\overline{\mathcal{F}_\delta}$ is the average fidelity with unitary noise only and $T$ is the number of gate steps. This result has a simple interpretation. With probability $(1-\kappa)^T$ no dissipative event takes place, and the fidelity is $\overline{\mathcal F_\delta}$. Otherwise, the last dissipative event resets the register, on average, to the maximally mixed state; this state is invariant under the rest of the circuit and has fidelity $1/N$ with any pure state.

To leading order in $\kappa$,
\begin{equation}
\overline{\mathcal{F}}\simeq(1-T\kappa)\overline{\mathcal{F}_\delta}+\frac{T\kappa}{N}=\overline{\mathcal{F}_\delta}-\kappa T\left(\overline{\mathcal{F}_\delta}-\frac{1}{N}\right)\ .
\label{eq:Fid_an}
\end{equation}

\begin{figure}[h!]
    \centering
    \includegraphics[width=0.327\linewidth]{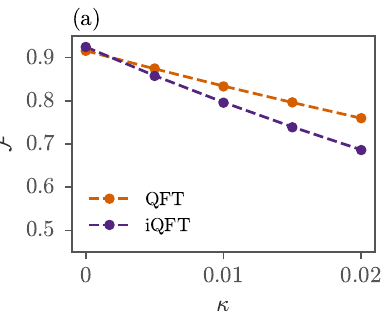}
    \includegraphics[width=0.327\linewidth]{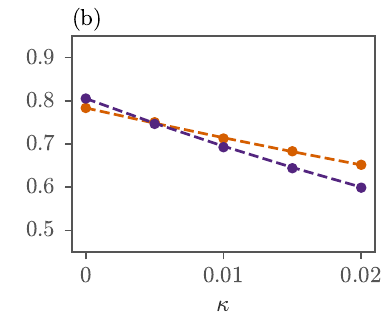}
    \includegraphics[width=0.327\linewidth]{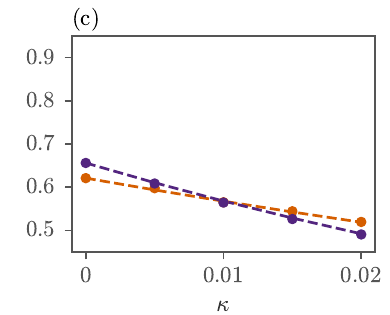}
    \caption{Average fidelity of the QFT (red) and iQFT (purple) for $n=4$ ($T_\mathrm{QFT}=10$, $T_\mathrm{iQFT}=16$) as a function of the dissipation strength $\kappa$, for coherent noise strengths $\delta\in\{0.06,0.10,0.14\}$. All panels share the same vertical axis. Symbols: simulation with static unitary noise and Kraus maps of rank $r=2$ redrawn at each step. Dashed lines: Eq.~\eqref{eq:avg_fid_exact}, with $\overline{\mathcal{F}_\delta}$ taken from the numerical value at $\kappa=0$. The iQFT has the higher fidelity only for small $\kappa$, below a threshold that grows with $\delta$.}
    \label{fig:fidelity_comparison}
\end{figure}

Coming back to Fig.~\ref{fig:time_correlation}(b), we note that the time-uncorrelated unitary noise reduces to the dissipative noise case. This implies that the functional form of Eq.~\eqref{eq:Fid_an} should also apply to this case. Indeed, we show in App.~\ref{app:uncorr_dissipative} that 
\begin{equation}
    \overline{\mathcal {F}_{\delta_\mathrm{unc}}}=1/N+(1-p)^T(1-1/N),\quad p=\delta^2+O(\delta^4)\ .
    \label{eq:fid_uncorr_dissipative}
\end{equation}
For uncorrelated noise, $\chi=T(1-1/N)$ and Eq.~\eqref{eq:fid_uncorr_dissipative} agrees with Eq.~\eqref{eq:chi_exact} to second order in $\delta$. It is thus the exact counterpart of Eq.~\eqref{eq:fid_delta_polynomials}; for static noise no such closed form exists.
This correspondence has two consequences. On the one hand, averaging over time-uncorrelated unitary errors yields an effectively non-unitary channel. On the other hand, this dissipation can be faithfully mimicked by uncorrelated unitary noise, at least at the level of the average fidelity~\cite{Samos2026dissinoise}. 

Observe that the rank $r$ of the dissipative Kraus map drops out of the averaged fidelity, as made explicit in Eq.~\eqref{eq:rank_ind}, in agreement with the universality found in Ref.~\cite{Samos2026dissinoise}. Hence, for a fixed coherent contribution $\overline{\mathcal{F}_\delta}$, dissipation penalises longer schedules more strongly, through the factor $T$. This is confirmed in Fig.~\ref{fig:fidelity_comparison}, where we plot the average fidelity of the QFT and iQFT schedules for different values of $\delta$. The dashed curves use Eq.~\eqref{eq:avg_fid_exact}, with $\overline{\mathcal{F}_\delta}$ extracted from $\kappa=0$. The agreement confirms that, in this regime, the dissipative contribution is controlled primarily by the circuit length.
\begin{figure}[h!]
    \centering
    \includegraphics[width=0.90\linewidth]{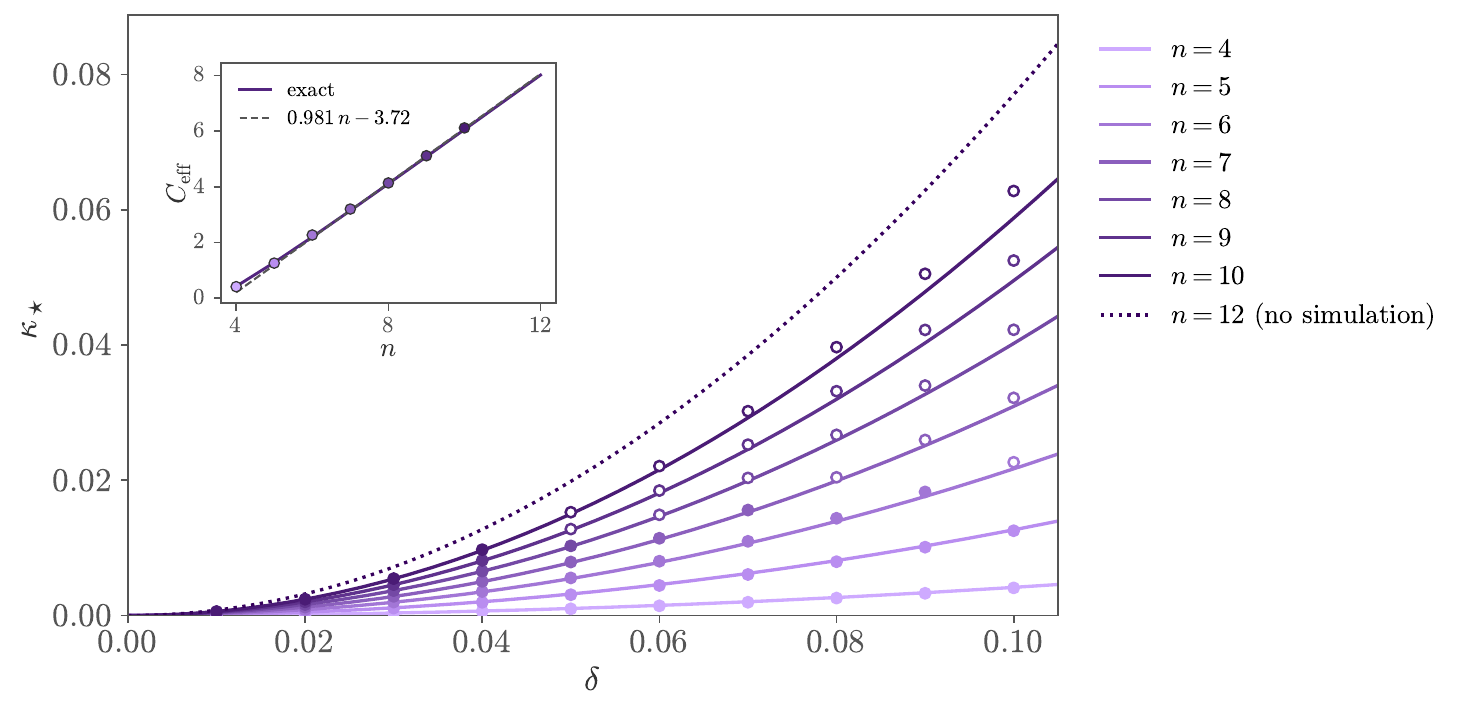}
    \caption{Equal-fidelity lines $\overline{\mathcal{F}}_\mathrm{QFT}=\overline{\mathcal{F}}_\mathrm{iQFT}$ in the $(\delta,\kappa)$ plane. The QFT-dominated region lies above each line, the iQFT-dominated region below it. Symbols: crossover obtained from the simulated $\overline{\mathcal F_\delta}$ and Eq.~\eqref{eq:avg_fid_exact}; open symbols mark crossovers at which the fidelity is below $0.5$. Solid lines: $1-e^{-C_\mathrm{eff}(n)\delta^2}$, Eq.~\eqref{eq:app_log_relation}, with the exact $C_\mathrm{eff}(n)$ of Eq.~\eqref{eq:scaling_crossover} (no fit). Dotted line: $n=12$, for which only the exact $C_\mathrm{eff}$ is available. Inset: exact $C_\mathrm{eff}(n)$ and its asymptotic form $0.981\,n-3.72$ (dashed).}
    \label{fig:fidelity_contour_equal_fid}
\end{figure}

It is now interesting to determine the crossover line $\kappa_\star(\delta,n)$ where the average fidelities of the QFT and iQFT schedules are equal. Taking into account the different lengths,
\begin{equation}
T_{\mathrm{QFT}}=\frac{n(n+1)}{2},\qquad T_{\mathrm{iQFT}}=n^2,
\label{eq:depths_schedules}
\end{equation}
the second-order expansion of $\overline{\mathcal{F}_\delta}$ in Eq.~\eqref{eq:chi_exact}, and the expression for the average fidelity in Eq.~\eqref{eq:avg_fid_exact}, we find a parabolic crossover in the coherent-noise strength (see details in App.~\ref{sec:ann_scale}):
\begin{equation}
\begin{split}
\kappa_\star = \delta^2\,C_{\mathrm{eff}}(n)+O(\delta^4),
&\qquad
C_{\mathrm{eff}}(n)=\frac{2\left[\chi_\mathrm{QFT}(n)-\chi_\mathrm{iQFT}(n)\right]}{n(n-1)(1-1/N)}\\
&=2An+2(A+B-C)+O(1/n)\,\simeq 0.981\,n-3.72\,.
\end{split}
\label{eq:scaling_crossover}
\end{equation}
While the first line is exact in this order,the second line corresponds to the large-$n$ limit, whose leading term is fixed by $A$ alone, while the constant also depends on $B$ and $C$. Notice that the prefactor $C_{\mathrm{eff}}(n)$ grows linearly with the size of the system at leading order, as can be seen in the inset panel of Fig.~\ref{fig:fidelity_contour_equal_fid}.
\begin{figure}[h!]
    \centering
    \includegraphics[width=0.78\linewidth]{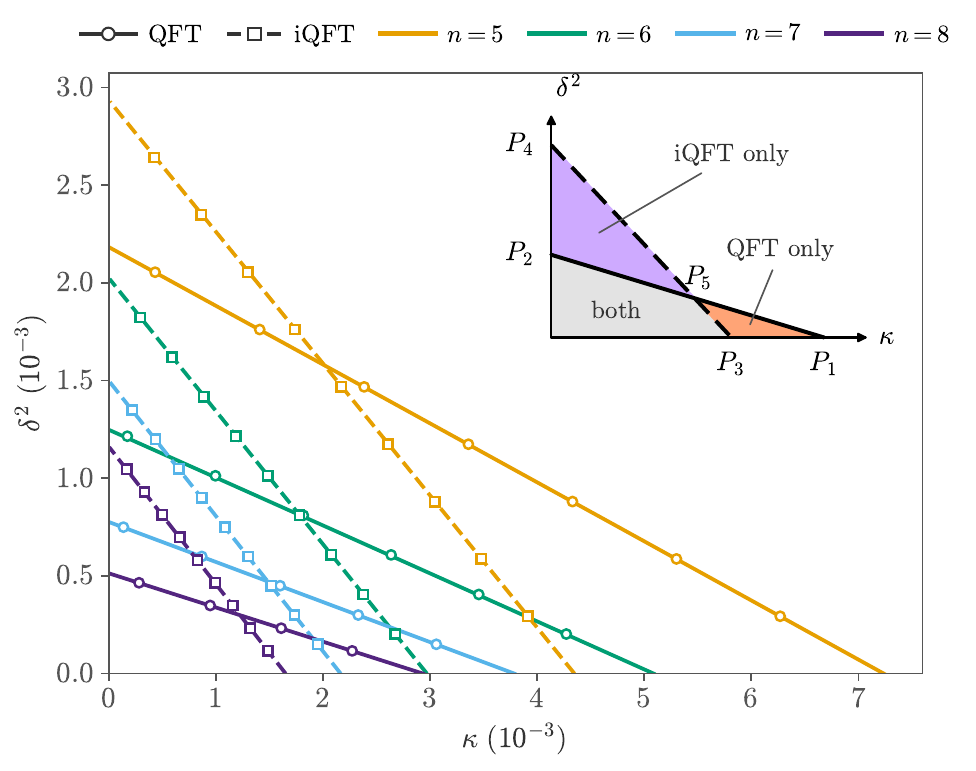}
    \caption{Contours of $\overline{\mathcal{F}}=0.9$ for the QFT (solid lines) and the iQFT (dashed lines), from Eq.~\eqref{eq:avg_fid_exact} with $\overline{\mathcal F_\delta}=e^{-\delta^2\chi(n)}$. For each contour, $\overline{\mathcal F}\geq0.9$ to its lower left. Inset: the region of valid $(\delta^2,\kappa)$ noise parameters splits into three areas: iQFT only (purple), QFT only (orange) and both (grey). Only the fraction of the area that is exclusive to the iQFT remains finite as $n$ grows, and it tends to one; the total area vanishes as $n^{-4}$.}
    \label{fig:fidelity_contour}
\end{figure}

Thus, the iQFT is preferred for $\kappa<\kappa_\star$, while the standard QFT is preferred for $\kappa>\kappa_\star$. The important point is that the threshold grows linearly with $n$ at fixed $\delta$, so the iQFT can tolerate a larger dissipative component as the register size increases.

Fig.~\ref{fig:fidelity_contour_equal_fid} shows this equal-fidelity boundary in the $(\delta,\kappa)$ plane. For each value of $n$, the region below the boundary is iQFT-dominated and the region above it is QFT-dominated. As $n$ increases, the boundary moves upward, in agreement with the scaling $\kappa_\star\propto n\delta^2$. This does not mean that absolute fidelity remains high for large $n$; it means that, among the two schedules, the iQFT becomes the better choice over a broader range of mixed-noise parameters.

As a consequence, it is desirable to further impose an absolute performance requirement. We show in Fig.~\ref{fig:fidelity_contour} the contours $\overline{\mathcal{F}}=0.9$ of both schedules. This plot makes clear that the relative advantage of a schedule and its usefulness at fixed target fidelity are distinct questions. The standard QFT allows for a larger purely dissipative tolerance because it is shorter. The iQFT allows for a larger coherent-noise tolerance because it suppresses the static coherent correlations. At low and intermediate system sizes, neither schedule uniformly dominates the useful parameter region, so the better choice depends on the experimentally relevant pair $(\delta^2,\kappa)$.

By computing the intersections with the axes for both schedules, it can be seen (App.~\ref{sec:ann_scale}) that, for fixed $n$ and fidelity threshold $1-\epsilon$, the region of valid $(\delta^2,\kappa)$ noise parameters splits into three areas, shown in the inset of Fig.~\ref{fig:fidelity_contour}: a purple region ($P_2P_4P_5$), where only the iQFT meets the threshold; an orange region ($P_1P_3P_5$), where only the QFT does; and a grey region, where both do. Relative to the total, the grey and orange areas shrink as $3C/(2An)$ and $C/(2An)$, so that the purple region tends to the whole acceptable area. This tendency can already be seen for the system sizes considered in Fig.~\ref{fig:fidelity_contour}.
Notice however that the acceptable area itself shrinks as $\epsilon^2/(2Cn^4)$, because the fidelity constraint becomes more restrictive for both circuits. The practical conclusion is therefore twofold: the iQFT becomes increasingly favourable relative to the standard QFT when static coherent noise is present, but this advantage is meaningful only inside the shrinking parameter region where the absolute fidelity remains acceptable.

\section{Conclusions}
\label{sec:conclusions} 

In this work, we have analysed the resilience of two circuits that implement the Quantum Fourier Transform in the presence of static unitary noise ($\delta$) and random dissipative noise ($\kappa$) acting on the whole register. Purely dissipative noise favours the shorter, standard QFT, while static $n$-body noise favours the iQFT, so that the two noise sources compete. We quantified this competition through the average state fidelity, Eq.~\eqref{eq:avg_fid_exact}, in which dissipation enters only as a global depolarising channel of weight $\kappa$, whatever the rank of the Kraus maps and whether they are static or not, and through the coherent exponent $\chi(n)$, Eq.~\eqref{eq:chi_exact}, which was evaluated exactly.

In the mixed regime, the crossover is parabolic in the coherent noise strength, $\kappa_\star\simeq C_\mathrm{eff}(n)\,\delta^2$, with a prefactor that grows linearly with system size. To second order in $\delta$, the iQFT therefore outperforms the standard QFT at fixed $(\delta,\kappa)$ for a sufficiently large number of qubits. However, this advantage typically emerges only once the output state has been substantially degraded. If a high-fidelity threshold is imposed, the window of acceptable parameters in the $(\delta^2,\kappa)$ plane shrinks as $n^{-4}$; inside it, the fraction accessible only to the iQFT grows with $n$ and tends to one.

This work is a natural extension of Ref.~\cite{ProsenZnidaric2001}, which was restricted to a purely unitary setting. We show that, in this extended setup, gate scrambling can remain a good strategy for improving performance in noisy processors. Crucially, though, the advantage of the iQFT requires the unitary noise to be static, whereas the dissipative noise can be correlated or uncorrelated in time. This scenario partially captures a realistic situation in which different gates are prone to the same kind of error.

The advantage of the iQFT is expected to be sensitive to the three underlying assumptions: the perturbation is an $n$-body random matrix, it acts once per gate on the whole register, and gates are executed sequentially. This work therefore opens several avenues for further research. It would be interesting to analyse the performance of the QFT and the iQFT under deviations from these assumptions, for instance if gates acting on disjoint qubits are executed in parallel~\cite{CleveWatrous00}, or if the static perturbation is local. Other rewritings of the QFT may also scramble the perturbation without additional gates: leaving each target qubit in a Pauli frame that is changed by every controlled phase and undone by the next gate, in the spirit of Pauli-frame randomisation and randomised compiling~\cite{Kern05,Wallman16,Hashim21}; merging the routing SWAPs with the controlled phases on a line~\cite{Fowler04,Maslov07}; or omitting the smallest rotations, as in the approximate QFT~\cite{Coppersmith94,Barenco96,Nam20}, or replacing the controlled phases by measurements and classically controlled rotations~\cite{Griffiths96,Baumer25}. Whether such rewritings also change the competition between coherent and dissipative errors is an open question. Finally, our setup remains an idealised model of current quantum processors, since both the unitary and the dissipative noise are all-to-all and, in this sense, ``more quantum'' (less local) than the circuit itself. A natural extension is to examine the competition with local dissipation and locality-constrained circuits.

\section*{Acknowledgements}
\begin{sloppypar}
This work was supported by the QuantERA II project ``DQUANT: A Dissipative Quantum Chaos perspective on Near-Term Quantum Computing'' (Grant Agreement No.~101017733, DOI: \nolinkurl{10.54499/QuantERA/0003/2021}), funded by
FCT-Portugal (NS, PR),
the Research Council of Norway, project ``IKTPLUSS-IKT og digital innovasjon -- 333979'' (SD, KW).
NS and PR acknowledge support from CeFEMA under contracts \nolinkurl{UID/04540/2025}, \nolinkurl{UID/PRR/04540/2025}, and \nolinkurl{UID/PRR2/04540/2025} with AI2 (DOIs: \nolinkurl{10.54499/UID/04540/2025}, \nolinkurl{10.54499/UID/PRR/04540/2025}, and \nolinkurl{10.54499/UID/PRR2/04540/2025}).
NS further acknowledges support from AEI through project PID2024-159024NB-C22, and from the Regional Government of Castilla y Le\'on through project BU011P25.
K\.Z acknowledges funding from the European Union under the ERC Advanced Grant TAtypic (project No.~101142236).
PR further acknowledges support from FCT through the SCALE-QLT project (DOI: \nolinkurl{10.54499/2024.16192.PEX}).
TP is supported by ERC Advanced Grant No.~101096208 -- QUEST and by programme P1-0402 of the Slovenian Research and Innovation Agency (ARIS).
DJL and JB acknowledge support by the DFG through the cluster of excellence ML4Q (EXC 2004/2, project-id 390534769), CRC1639 NuMeriQS (project-id 511713970), and CRC TR185 OSCAR (project-id 277625399).
\end{sloppypar}

\section*{Data Availability}
The code and the numerical data used to generate the figures and Table~\ref{tab:chi} are openly available on Zenodo (\url{https://doi.org/10.5281/zenodo.24861062}).

\bibliography{bib_dissipativeQFT_v6}
\onecolumn\newpage
\appendix

\section{Sampling of the noise models}
\label{sec:ann_sample}

In order to sample coherent unitary noise, we draw Hermitian matrices from the Gaussian Unitary Ensemble (GUE): we sample a Ginibre matrix $G$, make it Hermitian and exponentiate $-\I\delta V$ with $\delta\in\mathbb{R}$:
\begin{equation}
    V=\frac{1}{\sqrt{2N}}(G+ G^\dagger), \quad \forall 1\leq i,j \leq N, \quad G_{ij} \sim \mathcal{N}(0,\frac{1}{2})+\I\,\mathcal{N}(0,\frac{1}{2}), \quad G\in \mathbb{C}^{N\times N},
\end{equation}
with $\mathcal{N}(\mu,\sigma^2)$ the Gaussian probability distribution centred at $\mu$ with variance $\sigma^2$. The factor $1/\sqrt{2N}$ ensures that $\overline{V_{mn}V_{kl}}=\delta_{ml}\delta_{nk}/N$, i.e.\ $N^{-1}\overline{\Tr V^2}=1$. The operator $e^{-\I\delta V}$ is unitary, and the corresponding superoperator is $e^{-\I\delta V}\otimes e^{\I\delta V^*}$.

For the sampling of the Kraus maps, we generate an $rN \times rN$ Haar-random unitary matrix from the Circular Unitary Ensemble (CUE) by orthogonalising a Ginibre matrix, fixing the phases of the diagonal of the triangular factor as in Ref.~\cite{Mezzadri07}, and then take $r$ blocks of size $N\times N$ from it.
\begin{equation}
    \begin{gathered}
        G \in \mathbb{C}^{rN\times rN}, \quad \forall 1\leq i,j \leq rN, \quad G_{ij} \sim \mathcal{N}(0,\frac{1}{2})+\I\,\mathcal{N}(0,\frac{1}{2}),\\
        G = Q\,S \quad \textrm{(QR decomposition, $S$ upper triangular)} ,\\
        Q=
        \begin{pmatrix}
        Q_{11} & Q_{12} & \cdots & Q_{1r} \\
        Q_{21} & Q_{22} & \cdots & Q_{2r} \\
        \vdots & \vdots & \ddots & \vdots \\
        Q_{r1} & Q_{r2} & \cdots & Q_{rr}
        \end{pmatrix}
        \quad \textrm{with} \quad Q_{ij} \in \mathbb{C}^{N \times N}.\\
    \end{gathered}
\end{equation}
Choosing any column $c$ of sub-matrices from $Q$ we get
\begin{equation}
\begin{gathered}
    K_\mu = Q_{\mu c}, \\
    \sum_{\mu=1}^r K_\mu^\dagger K_\mu=\mathds{1} \quad \textrm{(by unitarity of }Q),
\end{gathered}
\end{equation}
a set of $r$ valid $N\times N$ Kraus operators.

\section{Fidelity expansion and connected two-point correlator}
\label{app:fid_corr}
In this appendix, we shall derive the second-order expansion of the fidelity in terms of a connected two-point correlator. We basically reproduce the derivation done in Ref.~\cite{ProsenZnidaric2001} but with a different definition of the fidelity (the standard one) and in more detail.

We start from the definition of the fidelity between the ideal and noisy pure states:
\begin{equation}
\mathcal{F}_\delta \equiv \bra{\psi_0}\tilde U^\dagger(T,0)U(T,0)\ket{\psi_0}\bra{\psi_0}U^\dagger(T,0)\tilde U(T,0)\ket{\psi_0},
\end{equation}
where $U(t,t')=U(t)U(t-1)\cdots U(t'+1)$, with $t'<t$, and $\tilde U(t)$ is the noisy gate generated by the Hermitian operator $V(t)$ that perturbs the ideal gate:
\begin{equation}
\tilde U(t) = e^{-\I\delta V(t)}U(t).
\end{equation}
We shall now work in the Heisenberg picture where the perturbation is given by
\[V(t,t') = U^\dagger(t,t')V(t)U(t,t').\]
Let us define the operator $\mathcal{V}_\delta(T)\equiv \tilde U^\dagger(T,0)U(T,0)$ and rewrite it by properly inserting identity operators:
\begin{equation}
    \begin{split}
    \mathcal{V}_\delta(T)&= \tilde U^\dagger(T-1,0)U^\dagger(T)e^{\I\delta V(T)}U(T,0)= \tilde U^\dagger(T-1,0)\ \mathds{1}\ U^\dagger(T)e^{\I\delta V(T)}U(T,0)\\
    &=\tilde U^\dagger(T-2,0)U(T-2,0)\ e^{\I\delta V(T-1,0)}e^{\I\delta V(T,0)}=\dotsb = \overrightarrow{\prod_{t=1}^T} e^{\I\delta V(t,0)}\,,
    \end{split}
\end{equation}
where $\overrightarrow{\prod}_{t=1}^{T}X_t\equiv X_1X_2\cdots X_T$, i.e.\ later times stand to the right. For convenience, let us relabel $V(t,0)$ as $V_t$, and expand each exponential in a power series:
\begin{equation}
\mathcal{V}_\delta(T)=\sum_{m_1,\ldots,m_T\ge 0}
\frac{(\I\delta)^{m_1+\cdots+m_T}}{m_1!\cdots m_T!}
\overrightarrow{\prod_{t=1}^{T}}V_t^{m_t} = \sum_{m=0}^{\infty}(\I\delta)^m
\sum_{\substack{m_1,\ldots,m_T\ge 0\\m_1+\cdots+m_T=m}}
\frac{1}{m_1!\cdots m_T!}
\overrightarrow{\prod_{t=1}^{T}}V_t^{m_t},
\label{eq:multi-index}
\end{equation}
where we have defined the total order $m\equiv m_1+\cdots+m_T$. By multiplying and dividing by $m!$, we recognise the multinomial coefficient $\binom{m}{m_1,\ldots,m_T}=\frac{m!}{m_1!\cdots m_T!}$, which counts the degeneracy of the terms with the same total order $m$:
\begin{equation}
\mathcal{V}_\delta(T)=\sum_{m=0}^{\infty}\frac{(\I\delta)^m}{m!}
\sum_{\substack{m_1,\ldots,m_T\ge 0\\m_1+\cdots+m_T=m}}
\binom{m}{m_1,\ldots,m_T}
\overrightarrow{\prod_{t=1}^{T}}V_t^{m_t}.
\label{eq:one-m-sum-multinomial}
\end{equation}
Now we shall rewrite the sum as a sum over tuples of time labels $t_1,\ldots,t_m$:
\begin{equation}
\mathcal{V}_\delta(T)
=\sum_{m=0}^{\infty}\frac{(\I\delta)^m}{m!}
\sum_{t_1,\ldots,t_m=1}^{T}
\overset{\rightarrow}{\mathcal T}\left(V(t_1,0)\cdots V(t_m,0)\right)\ ,
\label{eq:ordered-series}
\end{equation}
where $\overset{\rightarrow}{\mathcal T}$ is the anti-time-ordering operator, which places later times to the right. The equivalence between Eqs.~\eqref{eq:one-m-sum-multinomial} and \eqref{eq:ordered-series} is combinatorial. To see it, we invite the reader to carry out the explicit expansion of the $m=2$ term for $T=3$:
\begin{equation}
\sum_{\substack{m_1,m_2,m_3\ge 0\\m_1+m_2+m_3=2}}
\binom{2}{m_1,m_2,m_3}
\overrightarrow{\prod_{t=1}^{3}}V_t^{m_t}
=V_1^2+2V_1V_2+2V_1V_3+V_2^2+2V_2V_3+V_3^2,
\label{eq:m2-occup}
\end{equation}
and compare with the time-ordering regrouping of the $3^2=9$ tuples:
\begin{equation}
\sum_{t_1,t_2=1}^{3}\overset{\rightarrow}{\mathcal T}\left(V_{t_1}V_{t_2}\right)
=V_1^2+2V_1V_2+2V_1V_3+V_2^2+2V_2V_3+V_3^2.
\label{eq:m2-ordered}
\end{equation}

Hence, the fidelity can be written as
\begin{equation}
    \begin{split}
    \mathcal{F}_\delta &=\bra{\psi_0}\mathcal{V}_\delta(T)\ket{\psi_0}\bra{\psi_0}\mathcal{V}_\delta^\dagger(T)\ket{\psi_0}\\
    &=\sum_{m,m'}\frac{(\I\delta)^{m}(-\I\delta)^{m'}}{m!m'!} \sum_{t_1,\ldots,t_m=1}^{T}\sum_{t'_1,\ldots,t'_{m'}=1}^{T}\\
&\qquad\times\bra{\psi_0}\overset{\rightarrow}{\mathcal T}\left(V_{t_1}\cdots V_{t_m}\right)\ket{\psi_0}\bra{\psi_0}\overset{\leftarrow}{\mathcal T}\left(V_{t'_1}\cdots V_{t'_{m'}}\right)\ket{\psi_0},
    \end{split}
\end{equation}
where $\overset{\leftarrow}{\mathcal T}$ is the time-ordering operator. By keeping only the terms up to second order, we get
\begin{equation}
    \begin{split}
    \mathcal{F}_\delta &=1 + \I\delta\sum_{t=1}^T \bra{\psi_0}V_t\ket{\psi_0} - \I\delta\sum_{t=1}^T \bra{\psi_0}V_t\ket{\psi_0} \\
    &-\frac{\delta^2}{2}\sum_{t,t'}\Big(
\mel{\psi_0}{V_{t'}V_{t}}{\psi_0}
+\mel{\psi_0}{V_{t}V_{t'}}{\psi_0}
-2\mel{\psi_0}{V_{t'}}{\psi_0}\mel{\psi_0}{V_{t}}{\psi_0}
\Big)
+O(\delta^3).
    \end{split}
    \label{eq:F-second-order-raw}
\end{equation}
The first-order terms cancel, and we are left with the second-order contribution. Since the double sum is symmetric under $t\leftrightarrow t'$, Eq.~\eqref{eq:F-second-order-raw} can be written compactly as
\begin{equation}
    \begin{split}
\mathcal{F}_\delta &= 1-\delta^2\sum_{t,t'}\Big(\mel{\psi_0}{V_{t'}V_{t}}{\psi_0}-\mel{\psi_0}{V_{t'}}{\psi_0}\mel{\psi_0}{V_{t}}{\psi_0}\Big)+O(\delta^3)\\
&= 1-\delta^2\Big(\mel{\psi_0}{W^2}{\psi_0}-\mel{\psi_0}{W}{\psi_0}^2\Big)+O(\delta^3),
    \end{split}
    \label{eq:F-variance}
\end{equation}
with $W\equiv\sum_{t=1}^TV_t$. To second order, the loss of fidelity is $\delta^2$ times the variance of the accumulated Heisenberg perturbation $W$ in the input state. The fidelity still depends on the input state $\ket{\psi_0}$. In the following we average it over two different sets of input states.

\subsection{Average over the computational basis}
\label{app:comp_basis}
We first average over the states of the computational basis $\{\ket{\bm m}\}_{\bm m=0}^{N-1}$, and define the symmetric and disconnected two-point functions
\begin{equation}
C(t,t')\equiv\frac{1}{N}\Tr\left(V_{t'}V_t\right),\qquad D(t,t')\equiv \frac{1}{N}\sum_{\bm{m}}\mel{\bm{m}}{V_{t'}}{\bm{m}}\mel{\bm{m}}{V_{t}}{\bm{m}}.
\end{equation}
Inserting the identity $\sum_{\bm n}\ketbra{\bm n}{\bm n}$ in $C(t,t')$, the diagonal terms $\bm n=\bm m$ cancel $D(t,t')$, and the averaged fidelity is given by the connected two-point function $C^{\mathrm{cb}}_{\mathrm{conn}}(t,t')\equiv C(t,t')-D(t,t')$:
\begin{equation}
\begin{gathered}
\frac{1}{N}\sum_{\bm m}\mathcal{F}_\delta(\bm m) = 1 - \delta^2\sum_{t,t'}C^{\mathrm{cb}}_{\mathrm{conn}}(t,t') + O(\delta^3),\\
C^{\mathrm{cb}}_{\mathrm{conn}}(t,t')=\frac{1}{N}\sum_{\bm m\neq\bm n}\mel{\bm m}{V_{t'}}{\bm n}\mel{\bm n}{V_{t}}{\bm m}.
\end{gathered}
\label{eq:conn_cb}
\end{equation}

Let us now average over the noise. Since the GUE measure is invariant under unitary conjugation, the Heisenberg-evolved operators $V_t$ satisfy 
\begin{equation}
\overline{V}=0\ ,\quad \overline{V_{ab}V_{cd}}=\frac{1}{N}\delta_{ad}\delta_{bc},
\label{eq:gue_moment}
\end{equation}
which corresponds to the normalisation $N^{-1}\,\overline{\Tr V^2}=1$ (see App.~\ref{sec:ann_sample}).

\emph{Uncorrelated noise.} If the $V(t)$ are independent, only the terms with $t=t'$ survive. Each gives $\overline{\mel{\bm m}{V_t}{\bm n}\mel{\bm n}{V_t}{\bm m}}=1/N$, so that $C^{\mathrm{cb}}_{\mathrm{conn}}(t,t)=(N-1)/N$ and
\begin{equation}
\overline{\mathcal{F}_{\delta_{\mathrm{unc}}}}\simeq 1 - \delta^2T\Bigl(1-\frac{1}{N}\Bigr)\ .
\label{eq:app_uncorr}
\end{equation}

\emph{Static noise.} If $V(t)\equiv V$, then $V_t=U^\dagger(t,0)\,V\,U(t,0)$. For $t\geq t'$, Eq.~\eqref{eq:gue_moment} gives
\begin{equation}
    \begin{split}
\overline{\mel{\bm m}{V_{t'}}{\bm n}\mel{\bm n}{V_{t}}{\bm m}}
&=\frac{1}{N}\mel{\bm m}{U^\dagger(t',0)U(t,0)}{\bm m}\mel{\bm n}{U^\dagger(t,0)U(t',0)}{\bm n}\\
&=\frac{1}{N}\mel{\bm m_{t'}}{U(t,t')}{\bm m_{t'}}\mel{\bm n_{t'}}{U(t,t')}{\bm n_{t'}}^{*},
    \end{split}
\end{equation}
where we have used $U(t,0)=U(t,t')U(t',0)$ and defined $\ket{\bm m_{t'}}\equiv U(t',0)\ket{\bm m}$, the basis state evolved by the ideal circuit up to step $t'$. The terms with $t<t'$ follow by exchanging $t$ and $t'$. Summing over $\bm m\neq\bm n$,
\begin{equation}
\overline{\mathcal{F}_{\delta}}\simeq1-\frac{\delta^2}{N^2}\sum_{t,t'}\Big(\abs{\Tr U(t,t')}^2-\sum_{\bm m}\abs{\mel{\bm m_{t'}}{U(t,t')}{\bm m_{t'}}}^2\Big),
\label{eq:chi_cb}
\end{equation}
with $U(t,t')\equiv U^\dagger(t',t)$ for $t<t'$. The first term depends only on the ideal sub-circuit $U(t,t')$. The second depends on how the computational basis is mapped by the circuit up to step $t'$.

\subsection{Average over Haar-random states}
\label{app:haar}
The dependence on the basis disappears if we average over Haar-random input states. Their first two moments are
\begin{equation}
\overline{\mel{\psi_0}{A}{\psi_0}}=\frac{\Tr A}{N},\qquad
\overline{\mel{\psi_0}{A}{\psi_0}\mel{\psi_0}{B}{\psi_0}}=\frac{\Tr A\Tr B+\Tr AB}{N(N+1)},
\label{eq:haar_moments}
\end{equation}
for any operators $A$ and $B$. Applied to Eq.~\eqref{eq:F-variance}, they give
\begin{equation}
\frac{\Tr\left(V_{t'}V_t\right)}{N}-\frac{\Tr V_{t'}\Tr V_t+\Tr\left(V_{t'}V_t\right)}{N(N+1)}
=\frac{1}{N+1}\left[\Tr\left(V_{t'}V_t\right)-\frac{1}{N}\Tr V_{t'}\Tr V_t\right],
\end{equation}
which is the connected function of Eq.~\eqref{eq:conn}. Compared with Eq.~\eqref{eq:conn_cb}, the disconnected part $D(t,t')$ is replaced by the basis-independent quantity. The two averages differ by terms of relative order $1/N$, which depend on the basis. We use the Haar average throughout, as in the simulations, because it makes the fidelity a property of the circuit alone.

\subsection{Computing \texorpdfstring{$\chi(n)$}{chi(n)} for GUE}
\label{app:chi}
The GUE average of Eq.~\eqref{eq:conn} follows from two consequences of Eq.~\eqref{eq:gue_moment}. For any fixed operator $X$,
\begin{equation}
    \begin{split}
\overline{\Tr\left(VXVX^\dagger\right)}=\sum_{abcd}\overline{V_{ab}V_{cd}}\,X_{bc}X^\dagger_{da}&=\frac{1}{N}\sum_{a,b}X_{bb}X^\dagger_{aa}=\frac{\abs{\Tr X}^2}{N},\\
\text{and }\quad \overline{(\Tr V)^2}&=\sum_{a,b}\overline{V_{aa}V_{bb}}=1 .
    \end{split}
\label{eq:gue_identities}
\end{equation}

\emph{Uncorrelated noise.} Terms with $t\neq t'$ vanish. For $t=t'$, Eq.~\eqref{eq:gue_identities} with $X=\mathds 1$ gives $\overline{\Tr V_t^2}=N$ and $\overline{(\Tr V_t)^2}=1$. Then $\overline{C_{\mathrm{conn}}(t,t)}=(N-1/N)/(N+1)=1-1/N$, and we recover Eq.~\eqref{eq:app_uncorr}: for $t=t'$ the Haar and computational-basis averages coincide.

\emph{Static noise.} For $t\geq t'$, cyclicity of the trace and $U(t,0)U^\dagger(t',0)=U(t,t')$ give
\begin{equation}
\Tr\left(V_{t'}V_t\right)=\Tr\left[U^\dagger(t',0)\,V\,U(t',0)\,U^\dagger(t,0)\,V\,U(t,0)\right]=\Tr\left[V\,U^\dagger(t,t')\,V\,U(t,t')\right],
\end{equation}
while $\Tr V_t=\Tr V$ for all $t$. Using Eq.~\eqref{eq:gue_identities} with $X=U^\dagger(t,t')$,
\begin{equation}
\overline{C_{\mathrm{conn}}(t,t')}=\frac{1}{N+1}\left[\frac{\abs{\Tr U(t,t')}^2}{N}-\frac{1}{N}\right]=\frac{N}{N+1}\,\frac{\abs{\Tr U(t,t')}^2-1}{N^2}.
\end{equation}
Summing over $t,t'$ gives Eq.~\eqref{eq:chi_exact}.

\section{Computation of the average fidelity}
\label{app:avg_fid}

\subsection{Computation of Eq.~\texorpdfstring{\eqref{eq:avg_fid_exact}}{(avg\_fid\_exact)}}
\label{app:avg_fid_kraus}
Each gate is given by the diluted channel of Eq.~\eqref{eq:diluted_channel},
\begin{equation}
\Phi_t=(1-\kappa)\,\tilde{\mathcal U}_t+\kappa\,\mathcal K_t,\qquad
\tilde{\mathcal U}_t(\rho)\equiv\tilde U_t\rho\,\tilde U_t^\dagger,\qquad
\mathcal K_t(\rho)\equiv\sum_{\mu=1}^rK_{\mu,t}\rho K_{\mu,t}^\dagger ,
\end{equation}
and the output state is $\rho_T=\Phi_T\circ\cdots\circ\Phi_1(\rho_0)$, Eq.~\eqref{eq:full_noise}. The Kraus maps of different steps are drawn independently of each other and of the coherent noise. Since $\rho_T$ is linear in each $\mathcal K_t$, we can average over the Kraus maps step by step, replacing each $\mathcal K_t$ by
\begin{equation}
\overline{\mathcal K}(\rho)\equiv\overline{\sum_{\mu=1}^rK_\mu\rho K_\mu^\dagger}.
\end{equation}

\emph{Average of the Kraus map.} The $K_\mu$ are the $N\times N$ blocks of an $rN\times rN$ Haar-random unitary. Their ensemble is therefore invariant under $K_\mu\to WK_\mu$ for every unitary $W$ acting on the register. Hence $W\,\overline{\mathcal K}(\rho)\,W^\dagger=\overline{\mathcal K}(\rho)$ for every $W$. An operator that commutes with all unitaries is a multiple of the identity, and $\overline{\mathcal K}$ preserves the trace. Therefore
\begin{equation}
\overline{\mathcal K}(\rho)=\mathcal R(\rho)=\frac{\mathds 1}{N} ,\quad\text{with}\quad  \mathcal{R}(X)\equiv\frac{\Tr(X)}{N}\,\mathds 1\ ,
\label{eq:kraus_average}
\end{equation}
for every rank $r$.

\emph{Sum over histories.} The averaged step is $(1-\kappa)\,\tilde{\mathcal U}_t+\kappa\,\mathcal R$. Expanding the product over the $T$ steps gives a sum over histories, each with a set of steps at which the dissipative branch acts. Two properties of $\mathcal R$ make the sum trivial: 
\begin{enumerate}
    \item The maximally mixed state is invariant under unitaries: $(\tilde{\mathcal U}_t\circ\mathcal R)(\rho)=\tilde{U}_t\frac{\mathds{1}}{N}\tilde{U}_t^\dagger\Tr\rho=\mathcal R(\rho)$.
    \item For any trace-preserving map $\mathcal A$, we have $(\mathcal R\circ\mathcal A)(\rho)= \frac{\Tr\mathcal{A}(\rho)}{N}\mathds 1=\mathcal R(\rho)$.
\end{enumerate}
As a consequence, every history with at least one dissipative event reduces to $\mathcal R$, while the only non-trivial history is the one with no dissipative events, which has probability $(1-\kappa)^T$. It is then easy to see that the final averaged state is 
\begin{equation}
\overline{\rho_T}^{\,K}=(1-\kappa)^T\,\tilde U(T,0)\,\rho_0\,\tilde U^\dagger(T,0)+\bigl[1-(1-\kappa)^T\bigr]\frac{\mathds 1}{N},
\label{eq:rank_ind}
\end{equation}
where $\tilde U(T,0)=\tilde U_T\cdots\tilde U_1$ is the circuit with coherent noise only, and the overline with superscript $K$ denotes the average over the Kraus maps only.

\emph{Fidelity.} The fidelity with the ideal output $\ket\Psi=U(T,0)\ket{\psi_0}$ follows from Eq.~\eqref{eq:rank_ind}:
\begin{equation}
\mel{\Psi}{\overline{\rho_T}^{\,K}}{\Psi}=(1-\kappa)^T\,\mathcal F_\delta+\frac{1-(1-\kappa)^T}{N},
\end{equation}
where $\mathcal F_\delta=\abs{\mel{\psi_0}{U^\dagger(T,0)\tilde U(T,0)}{\psi_0}}^2$ is the fidelity with coherent noise only. This holds for every input state and every realisation of the coherent noise. Averaging over both yields
\begin{equation}
\overline{\mathcal{F}}=\frac{1}{N}+(1-\kappa)^T\left(\overline{\mathcal{F}_\delta}-\frac{1}{N}\right)\ .
\label{eq:app_fidelity_finalexpression}
\end{equation}

\subsection{Computation of Eq.~\texorpdfstring{\eqref{eq:fid_uncorr_dissipative}}{(fid\_uncorr\_dissipative)}}
\label{app:uncorr_dissipative}
For time-uncorrelated coherent noise, the $V(t)$ are independent, and the noise average factorises gate by gate:
\begin{equation}
\overline{\rho_T}=\mathcal E\circ\mathcal U_T\circ\cdots\circ\mathcal E\circ\mathcal U_1(\rho_0),\qquad
\mathcal U_t(\rho)\equiv U_t\rho\, U_t^\dagger,\qquad
\mathcal E(\rho)\equiv\overline{e^{-\I\delta V}\rho\, e^{\I\delta V}} .
\end{equation}

The GUE measure is invariant under unitary conjugation, $V\to WVW^\dagger$. Hence $\mathcal E$ is covariant,
\begin{equation}
\mathcal E\left(W\rho W^\dagger\right)=W\,\mathcal E(\rho)\,W^\dagger\qquad\forall\, W .
\end{equation}
Under conjugation by unitaries, the space of square matrices splits into two irreducible subspaces: the multiples of the identity and the traceless matrices. By Schur's lemma, $\mathcal E$ acts on each of them as a multiple of the identity map. Trace preservation fixes $\mathcal E(\mathds 1)=\mathds 1$, and $\mathcal E(X)=\lambda X$ for $\Tr X=0$. Writing $\rho=\mathds 1/N+(\rho-\mathds 1/N)$, we obtain
\begin{equation}
\mathcal E(\rho)=\lambda\,\rho+(1-\lambda)\,\mathcal R(\rho) ,
\label{eq:app_form_by_schur}
\end{equation}
with $\mathcal R$ defined in Eq.~\eqref{eq:kraus_average}. Moreover, the value of $\lambda$ is fixed by taking the trace of the vectorised version of Eq.~\eqref{eq:app_form_by_schur}:
\begin{equation}
\overline{\abs{\Tr e^{-\I\delta V}}^2}=\lambda N^2+(1-\lambda)
\quad\Longrightarrow\quad
\lambda=\frac{\overline{\abs{\Tr e^{-\I\delta V}}^2}-1}{N^2-1}.
\end{equation}
Expanding the above expression to second order and using Eq.~\eqref{eq:gue_identities} gives
\begin{equation}
\lambda=\frac{N^2-\delta^2(N^2-1)-1}{N^2-1}+ O(\delta^4)=1-\delta^2+O(\delta^4).
\end{equation}

Hence we can write Eq.~\eqref{eq:app_form_by_schur} as
\begin{equation}
    \mathcal E(\rho)=(1-\delta^2)\,\rho+\delta^2\,\mathcal R(\rho)+O(\delta^4), 
\end{equation}
allowing us to identify the effective dissipation parameter $\kappa\to p\equiv1-\lambda=\delta^2+O(\delta^4)$, and obtain
\begin{equation}
    \overline{\mathcal{F}_{\delta_{\mathrm{unc}}}}=\frac1N+(1-p)^T\Bigl(1-\frac1N\Bigr)\ .
\end{equation}

\section{Scaling analysis}
\label{sec:ann_scale}

In this Appendix we find the crossover line $\kappa_\star(\delta,n)$ where the average fidelities of the QFT and the iQFT are equal. The two schedules of the QFT algorithm differ in their length, $T_\mathrm{iQFT}-T_\mathrm{QFT}=n(n-1)/2$ (see Eq.~\eqref{eq:depths_schedules}).

Taking Eq.~\eqref{eq:app_fidelity_finalexpression} and setting $\overline{\mathcal{F}_{\mathrm{QFT}}}=\overline{\mathcal{F}_{\mathrm{iQFT}}}$ at $\kappa=\kappa_\star$,
\begin{equation}
(1-\kappa_\star)^{T_{\mathrm{iQFT}}-T_{\mathrm{QFT}}}
=\frac{\overline{\mathcal{F}_{\delta}^{\mathrm{QFT}}}-1/N}{\overline{\mathcal{F}_{\delta}^{\mathrm{iQFT}}}-1/N}\ .
\end{equation}
Expanding the right-hand side with Eq.~\eqref{eq:chi_exact},
\begin{equation}
\frac{\overline{\mathcal{F}_{\delta}^{\mathrm{QFT}}}-1/N}{\overline{\mathcal{F}_{\delta}^{\mathrm{iQFT}}}-1/N}
=1-\delta^2\,\frac{\chi_\mathrm{QFT}(n)-\chi_\mathrm{iQFT}(n)}{1-1/N}+O(\delta^4),
\end{equation}
and taking logarithms on both sides we obtain
\begin{equation}
-\log(1-\kappa_\star)
=\delta^2\,\frac{2\left[\chi_\mathrm{QFT}(n)-\chi_\mathrm{iQFT}(n)\right]}{n(n-1)\,(1-1/N)}+O(\delta^4)\,.
\label{eq:app_log_relation}
\end{equation}
Inserting $\chi_\mathrm{QFT}=An^3+Bn^2+O(n)$ and $\chi_\mathrm{iQFT}=Cn^2+O(n)$ and expanding at large $n$,
\begin{equation}
-\log(1-\kappa_\star)
\simeq
\delta^2\left[2An+2(A+B-C)+O(1/n)\right].
\end{equation}
Since $\kappa_\star=O(\delta^2)$, $-\log(1-\kappa_\star)=\kappa_\star+O(\delta^4)$, and we obtain Eq.~\eqref{eq:scaling_crossover} from the main text. For all $\kappa<\kappa_\star$ the iQFT has the higher fidelity. With the asymptotic coefficients of Eqs.~\eqref{eq:corr} and \eqref{eq:corr_imp}, the first two terms reproduce the exact $C_\mathrm{eff}(n)$ within $1.5\%$ for $n\geq6$.

So far we have only required the equality of both fidelities. However, this might be insufficient since nothing prevents these values from being low, signalling a significant deterioration of the target state. To prevent this, we shall further impose a high fidelity threshold $\mathcal{F}\geq 1-\epsilon$ that results in $\epsilon\geq \kappa T+\delta^2\chi(n)$ up to terms of relative order $1/N$ and to leading order in $\kappa$ and $\delta^2$. Explicitly
\begin{equation}
\epsilon\geq\delta ^2 \chi_\mathrm{QFT}(n)+\kappa  \left(\dfrac{n^2+n}{2}\right)\quad \text{for QFT, and} \quad \epsilon\geq\delta ^2\chi_\mathrm{iQFT}(n)+\kappa n^2 \quad \text{for iQFT}.
\label{eq:app_threshold}
\end{equation}

These are the triangles $OP_1P_2$ and $OP_3P_4$ in the inset of Fig.~\ref{fig:fidelity_contour}, with
\begin{equation}
P_1:\ \kappa=\frac{2\epsilon}{n(n+1)},\qquad P_2:\ \delta^2=\frac{\epsilon}{\chi_\mathrm{QFT}},\qquad P_3:\ \kappa=\frac{\epsilon}{n^2},\qquad P_4:\ \delta^2=\frac{\epsilon}{\chi_\mathrm{iQFT}} .
\end{equation}
Both circuits meet the threshold only if $\kappa\leq\epsilon/n^2$ and $\delta^2\leq\epsilon/\chi_\mathrm{QFT}\simeq\epsilon/(An^3)$; at least one of them does only if $\kappa\leq2\epsilon/[n(n+1)]$ and $\delta^2\leq\epsilon/\chi_\mathrm{iQFT}\simeq\epsilon/(Cn^2)$. With $x=\kappa n^2/\epsilon$ and $y=\delta^2n^2/\epsilon$, the boundaries become $x/2+Any=1$ and $x+Cy=1$ at large $n$. They cross at $P_5$, with $x\simeq1-C/(2An)$ and $y\simeq1/(2An)$, and the three areas, in units of $\epsilon^2/n^4$, are
\begin{equation}
\text{both: }\frac{3}{4An},\qquad \text{QFT only: }\frac{1}{4An},\qquad \text{iQFT only: }\frac{1}{2C}-\frac{3}{4An},
\end{equation}
to leading order in $1/n$. Relative to the total, the first two decay as $3C/(2An)$ and $C/(2An)$ and the last one tends to one, while the total area decreases as $\epsilon^2/(2Cn^4)$.

\end{document}